\documentclass[11pt,a4paper]{amsart}
\usepackage[T1]{fontenc}
\usepackage[utf8]{inputenc}
\usepackage{amsmath,amssymb, mathtools}
\usepackage{graphicx,booktabs,xcolor}
\makeatletter
\providecommand{\res}[1]{\ifcsname res@#1\endcsname\csname res@#1\endcsname\else\textbf{\textcolor{red}{??#1??}}\PackageWarning{numbers}{Unknown result key `#1'}\fi}
\@namedef{res@abl-a-16h-16}{1.33}
\@namedef{res@abl-a-16h-32}{0.37}
\@namedef{res@abl-a-16h-48}{0.22}
\@namedef{res@abl-a-4h-16}{1.45}
\@namedef{res@abl-a-4h-32}{0.47}
\@namedef{res@abl-a-4h-48}{0.30}
\@namedef{res@abl-a-now-16}{3.34}
\@namedef{res@abl-a-now-32}{1.45}
\@namedef{res@abl-a-now-48}{0.93}
\@namedef{res@abl-ab-16h-16}{0.94}
\@namedef{res@abl-ab-16h-32}{0.23}
\@namedef{res@abl-ab-16h-48}{0.17}
\@namedef{res@abl-ab-4h-16}{0.97}
\@namedef{res@abl-ab-4h-32}{0.29}
\@namedef{res@abl-ab-4h-48}{0.24}
\@namedef{res@abl-ab-now-16}{1.18}
\@namedef{res@abl-ab-now-32}{0.59}
\@namedef{res@abl-ab-now-48}{0.52}
\@namedef{res@abl-floor-16}{0.90}
\@namedef{res@abl-floor-32}{0.13}
\@namedef{res@abl-floor-48}{0.04}
\@namedef{res@cool-2d3d-pct}{0.3}
\@namedef{res@cv16-2D-cihi}{\ensuremath{+0.03}}
\@namedef{res@cv16-2D-cilo}{\ensuremath{-0.03}}
\@namedef{res@cv16-2D-dmae}{\ensuremath{+0.00}}
\@namedef{res@cv16-2D-mfpod-mae}{1.34}
\@namedef{res@cv16-2D-mfpod-rmse}{2.15}
\@namedef{res@cv16-2D-pfold}{0.83}
\@namedef{res@cv16-2D-prog-mae}{1.33}
\@namedef{res@cv16-2D-prog-rmse}{2.15}
\@namedef{res@cv16-2D-pw}{0.50}
\@namedef{res@cv16-2D-won}{17/35}
\@namedef{res@cv16-2DE-cihi}{\ensuremath{+0.04}}
\@namedef{res@cv16-2DE-cilo}{\ensuremath{-0.02}}
\@namedef{res@cv16-2DE-dmae}{\ensuremath{+0.01}}
\@namedef{res@cv16-2DE-mfpod-mae}{1.34}
\@namedef{res@cv16-2DE-mfpod-rmse}{2.15}
\@namedef{res@cv16-2DE-pfold}{0.69}
\@namedef{res@cv16-2DE-prog-mae}{1.33}
\@namedef{res@cv16-2DE-prog-rmse}{2.13}
\@namedef{res@cv16-2DE-pw}{0.15}
\@namedef{res@cv16-2DE-won}{15/35}
\@namedef{res@cv16-2DEP-cihi}{\ensuremath{+0.03}}
\@namedef{res@cv16-2DEP-cilo}{\ensuremath{-0.03}}
\@namedef{res@cv16-2DEP-dmae}{\ensuremath{+0.00}}
\@namedef{res@cv16-2DEP-mfpod-mae}{1.33}
\@namedef{res@cv16-2DEP-mfpod-rmse}{2.14}
\@namedef{res@cv16-2DEP-pfold}{0.88}
\@namedef{res@cv16-2DEP-prog-mae}{1.33}
\@namedef{res@cv16-2DEP-prog-rmse}{2.13}
\@namedef{res@cv16-2DEP-pw}{0.32}
\@namedef{res@cv16-2DEP-won}{14/35}
\@namedef{res@cv16-E-cihi}{\ensuremath{-0.4}}
\@namedef{res@cv16-E-cilo}{\ensuremath{-3.3}}
\@namedef{res@cv16-E-dmae}{\ensuremath{-1.8}}
\@namedef{res@cv16-E-mfpod-mae}{17.3}
\@namedef{res@cv16-E-mfpod-rmse}{27.2}
\@namedef{res@cv16-E-pfold}{0.36}
\@namedef{res@cv16-E-prog-mae}{19.1}
\@namedef{res@cv16-E-prog-rmse}{34.1}
\@namedef{res@cv16-E-pw}{0.24}
\@namedef{res@cv16-E-won}{19/35}
\@namedef{res@cv16-EP-cihi}{\ensuremath{-3.6}}
\@namedef{res@cv16-EP-cilo}{\ensuremath{-6.7}}
\@namedef{res@cv16-EP-dmae}{\ensuremath{-5.1}}
\@namedef{res@cv16-EP-mfpod-mae}{14.5}
\@namedef{res@cv16-EP-mfpod-rmse}{23.3}
\@namedef{res@cv16-EP-pfold}{0.06}
\@namedef{res@cv16-EP-prog-mae}{19.5}
\@namedef{res@cv16-EP-prog-rmse}{35.3}
\@namedef{res@cv16-EP-pw}{\ensuremath{3\times10^{-8}}}
\@namedef{res@cv16-EP-won}{32/35}
\@namedef{res@cv16-mfpod-noltwo-mae}{1.07}
\@namedef{res@emax-mwh}{18.75}
\@namedef{res@emin-mwh}{18.58}
\@namedef{res@err-cru-nodes}{72}
\@namedef{res@err-cru-share}{94}
\@namedef{res@err-far}{0.0}
\@namedef{res@err-near}{82}
\@namedef{res@err-steps-near}{24}
\@namedef{res@err-top-floor}{0.2}
\@namedef{res@err-top-lift}{6.8}
\@namedef{res@ex-chosen-2d}{32}
\@namedef{res@ex-chosen-hist}{16\,h}
\@namedef{res@ex-floor-16}{0.97}
\@namedef{res@ex-floor-32}{0.14}
\@namedef{res@ex-floor-48}{0.05}
\@namedef{res@ex-lift64-16}{1.14}
\@namedef{res@ex-lift64-32}{0.48}
\@namedef{res@ex-lift64-48}{0.46}
\@namedef{res@ex-lift64net-16}{1.14}
\@namedef{res@ex-lift64net-32}{0.48}
\@namedef{res@ex-lift64net-48}{0.46}
\@namedef{res@ex-liftval-16}{1.05}
\@namedef{res@ex-liftval-32}{0.34}
\@namedef{res@ex-liftval-48}{0.29}
\@namedef{res@ex-net-16}{1.21}
\@namedef{res@ex-net-32}{0.84}
\@namedef{res@ex-net-48}{1.00}
\@namedef{res@ex-nruns}{10}
\@namedef{res@ex-pw-max}{0.002}
\@namedef{res@floor-mae-16}{0.90}
\@namedef{res@info-floor-mae}{0.04}
\@namedef{res@info-lift-mae}{0.17}
\@namedef{res@info-liftnet-gain}{0.004}
\@namedef{res@info-liftnet-mae}{0.165}
\@namedef{res@info-liftnet-won}{5/35}
\@namedef{res@info-mfpod-folds}{5/5}
\@namedef{res@info-mfpod-mae}{0.53}
\@namedef{res@info-mfpod-pfold}{0.005}
\@namedef{res@info-mfpod-won}{35/35}
\@namedef{res@info-mfpodb-folds}{5/5}
\@namedef{res@info-mfpodb-mae}{0.46}
\@namedef{res@info-mfpodb-pfold}{0.004}
\@namedef{res@info-mfpodb-won}{35/35}
\@namedef{res@info-progL0-folds}{5/5}
\@namedef{res@info-progL0-mae}{0.61}
\@namedef{res@info-progL0-pfold}{0.003}
\@namedef{res@info-progL0-won}{35/35}
\@namedef{res@info-progL1-folds}{5/5}
\@namedef{res@info-progL1-mae}{0.49}
\@namedef{res@info-progL1-pfold}{0.007}
\@namedef{res@info-progL1-won}{35/35}
\@namedef{res@info-progL2-folds}{5/5}
\@namedef{res@info-progL2-mae}{0.47}
\@namedef{res@info-progL2-pfold}{0.007}
\@namedef{res@info-progL2-won}{35/35}
\@namedef{res@lags-dense4h-48}{0.38}
\@namedef{res@lags-spaced24h-48}{0.17}
\@namedef{res@lags-spaced4h-48}{0.24}
\@namedef{res@lift-fold-max-48}{0.20}
\@namedef{res@lift-fold-min-48}{0.14}
\@namedef{res@lift-mae-48}{0.17}
\@namedef{res@mfpod-mae-48}{0.53}
\@namedef{res@mfpod-ratio-16}{1.1}
\@namedef{res@mfpod-ratio-48}{3.1}
\@namedef{res@modes-lift-1-16}{0.43}
\@namedef{res@modes-lstm-1-16}{0.86}
\@namedef{res@modes-lstm-share-1-16}{82}
\@namedef{res@modes-rot-1-16}{176}
\@namedef{res@nested-mae-48-n10}{0.36}
\@namedef{res@nested-mae-48-n22}{0.17}
\@namedef{res@nested-mae-48-n5}{0.96}
\@namedef{res@nodes-2d}{2\,316}
\@namedef{res@nodes-2d-eval}{685}
\@namedef{res@nodes-3d}{21\,042}
\@namedef{res@nodes-3d-eval}{5\,451}
\@namedef{res@nt10-floor-mae}{0.05}
\@namedef{res@nt10-folds}{5/5}
\@namedef{res@nt10-lift-mae}{0.37}
\@namedef{res@nt10-liftnet-mae}{0.35}
\@namedef{res@nt10-net-mae}{0.81}
\@namedef{res@nt10-pfold}{0.008}
\@namedef{res@nt10-ratio}{2.2}
\@namedef{res@nt10-won}{104/105}
\@namedef{res@nt22-floor-mae}{0.04}
\@namedef{res@nt22-folds}{5/5}
\@namedef{res@nt22-lift-mae}{0.17}
\@namedef{res@nt22-liftnet-mae}{0.165}
\@namedef{res@nt22-net-mae}{0.53}
\@namedef{res@nt22-pfold}{0.005}
\@namedef{res@nt22-ratio}{3.1}
\@namedef{res@nt22-won}{35/35}
\@namedef{res@nt5-floor-mae}{0.05}
\@namedef{res@nt5-folds}{5/5}
\@namedef{res@nt5-lift-mae}{0.90}
\@namedef{res@nt5-liftnet-mae}{0.89}
\@namedef{res@nt5-net-mae}{1.56}
\@namedef{res@nt5-pfold}{0.02}
\@namedef{res@nt5-ratio}{1.7}
\@namedef{res@nt5-won}{103/105}
\@namedef{res@order-avail-mae}{17.2}
\@namedef{res@order-first-mae}{1.33}
\@namedef{res@order-pfold}{0.002}
\@namedef{res@order-won}{35/35}
\@namedef{res@pyro-median-dev}{99}
\@namedef{res@pyro-share-low}{52}
\@namedef{res@pyro-share-near}{36}
\@namedef{res@pyro-step-change}{84}
\@namedef{res@ridge-mae-48-em10}{0.17}
\@namedef{res@ridge-mae-48-em12}{0.18}
\@namedef{res@ridge-mae-48-em8}{0.19}
\@namedef{res@rmse-lift-48}{0.36}
\@namedef{res@rmse-mfpod-48}{0.90}
\@namedef{res@rot-mae}{119}
\@namedef{res@sig-2D-inp-mae}{1.32}
\@namedef{res@sig-2D-inp-pfold}{0.55}
\@namedef{res@sig-2D-net-mae}{1.34}
\@namedef{res@sig-2D-pow-mae}{1.35}
\@namedef{res@sig-2D-pow-pfold}{0.61}
\@namedef{res@sig-P-inp-folds}{5/5}
\@namedef{res@sig-P-inp-mae}{9.63}
\@namedef{res@sig-P-inp-pfold}{0.03}
\@namedef{res@sig-P-inp-won}{33/35}
\@namedef{res@sig-P-net-mae}{14.5}
\@namedef{res@sig-P-pow-mae}{21.1}
\@namedef{res@sig-none-inp-mae}{85.9}
\@namedef{res@sig-none-net-mae}{17.3}
\@namedef{res@sig-none-pow-mae}{242.5}
\@namedef{res@tim-cpu}{Intel Xeon Processor @ 2.30GHz}
\@namedef{res@tim-fit-ms}{29}
\@namedef{res@tim-lift-ms}{1.4}
\@namedef{res@tim-mfpod16-ms}{6.9}
\@namedef{res@tim-mfpod48-ms}{4.6}
\@namedef{res@tim-ncpu}{2}
\@namedef{res@tim-pod-s}{0.6}
\makeatother
\usepackage[margin=2.5cm]{geometry}
\usepackage{tikz}
\usetikzlibrary{arrows.meta,positioning,fit,calc}
\usepackage[authoryear]{natbib}
\usepackage{subcaption}

\usepackage{hyperref}
\usepackage{xurl}      
\graphicspath{{fig/}}

\definecolor{notes}{HTML}{7B2D8E}

\newcommand{\src}[1]{{\footnotesize\path{#1}}}
\usepackage{xspace}
\newcommand{\celsius}{\ensuremath{{}^\circ\mathrm{C}}\xspace}
\newcommand{\degC}{\ensuremath{\,{}^\circ\mathrm{C}}\xspace}

\newcommand{\R}{\mathbb{R}}
\newcommand{\bs}[1]{\boldsymbol{#1}}
\newcommand{\Rot}{R}     
\newcommand{\tp}{\top}   

\definecolor{added}{HTML}{1F5FBF}

\usepackage[normalem]{ulem}

\title{Surrogate models for a graphite production furnace}

\author{Sondre T.~Galtung}
\address{Mathematics and Cybernetics, SINTEF Digital, Oslo, Norway}
\email{sondre.galtung@sintef.no}

\author{Giulia Robbiani}
\address{Mathematics and Cybernetics, SINTEF Digital, Oslo, Norway}
\email{giulia.robbiani@sintef.no}

\author{S{\o}lve Eidnes}
\address{Mathematics and Cybernetics, SINTEF Digital, Oslo, Norway}
\email{solve.eidnes@sintef.no}

\author{Ulrik Thisted}
\address{Energy and Technology, NORCE Norwegian Research Centre, Kristiansand, Norway}
\email{ulth@norceresearch.no}

\author{Manuel Sparta}
\address{Process Technology, Vianode, Kristiansand, Norway}
\email{manuel.sparta@vianode.com}

\date{\today}

\begin{document}

\begin{abstract}
The operating conditions in graphitisation furnaces make direct measurement of the product temperature during processing difficult. While modelling can be used to estimate the temperature, detailed 3D multiphysics simulations require significant computational resources and are generally not suitable for real-time use. We study a proof-of-concept graphitisation furnace, developed for research dissemination. A simplified two-dimensional (2D) axisymmetric model of the furnace runs fast, but it misrepresents the off-axis crucibles and deviates from the three-dimensional (3D) temperature field by \res{rot-mae}\degC on average. Our goal is to recover the 3D field from the 2D simulation and a few 3D training runs. Two multi-fidelity surrogates based on proper orthogonal decomposition (POD) and long short-term memory (LSTM) networks are compared, where one takes all inputs together while the other introduces them in stages. Given the 2D field as input, they perform similarly and gain little from other inputs. A lagged linear least-squares map from the 2D field to the 3D POD coefficients performs noticeably better, giving a mean absolute error of \res{lift-mae-48}\degC compared to the 3D simulation, about one-third of the error of the neural-network-based surrogates. However, the latter remain useful when no 2D simulation is available.
\end{abstract}

\maketitle

\section{Introduction}

Many high-temperature industrial processes are run without direct access to the information about the temperature inside the
material being processed. In graphitisation furnaces, petroleum coke is heated to temperatures well above 2000\degC.
Thermocouples cannot survive inside the charge, and so one must make use of other measurements, such as heating power and pyrometer readings.
Operators therefore rely on process recipes and simulation to judge how far, and how evenly, the charge has been heated \citep{shang2024,li2024}.

Three-dimensional, high-resolution finite\ element models can resolve the furnace geometry, including the crucibles that hold the carbon feedstock,
but are typically too computationally expensive to evaluate alongside a running process or inside an optimisation loop.
A possible engineering compromise is a two-dimensional axisymmetric model, which runs considerably faster
but must represent off-axis components as rotationally symmetric.
For the proof-of-concept furnace considered in this paper, five off-axis crucibles then become a single annulus of equal volume.
The annulus keeps the crucibles' thermal mass but not their conduction length. As a result, the 2D model heats the crucible
interiors too quickly, and its temperature field deviates from the 3D one by \res{rot-mae}\degC on
average, with transient errors of several hundred degrees. The 2D model is thus fast and physically meaningful,
but it cannot be used directly as an estimate of the 3D temperature field.

This is the setting that multi-fidelity modelling addresses: a low-fidelity (LF) model is combined with a small number of runs
of an accurate high-fidelity (HF) model to achieve near-HF accuracy at a computational cost close to that of the LF model~\citep{peherstorfer2018}.
For full spatio-temporal fields, multi-fidelity (MF) regression is usually performed in a reduced space. The HF field is compressed
with proper orthogonal decomposition (POD), and a regression model maps LF information to the HF POD coefficients.
\citet{conti2024} proposed MF-POD, in which a long short-term memory (LSTM) network performs this mapping.
In a recent extension, the same group suggests adding the inputs progressively, with each level adding a correction to the previous one \citep{conti2026}. Both methods report substantial gains over the LF model on benchmark partial differential equations (PDEs).

The case for using a neural network in these works rests on the observation that the LF-to-HF relation may be nonlinear,
parameter-dependent and dynamic. In \citet{conti2024}, the need for an LSTM is shown by comparison with a static feed-forward
network that maps LF to HF coefficients one time instant at a time. This comparison establishes that memory matters, but it
does not establish that nonlinearity matters. A linear map with memory, in which the HF coefficients are regressed on the
current and past LF coefficients, is the classical tool of linear system identification and hence a natural baseline.
Similar questions have been raised in time-series forecasting, where simple linear models with a lookback window have matched
or beaten far larger neural architectures \citep{zeng2023}.

The furnace problem presented in this work also differs from most multi-fidelity benchmarks in how the fidelity levels differ.
Typical examples obtain the LF model from the HF model by coarsening the mesh or time step, or by perturbing a physical coefficient \citep{conti2024}. Both levels then share the same geometry, so the LF error is local and fades as resolution
increases. In this paper, the LF model lives in a space of lower dimension and represents a different geometry.
The choice of a lower-dimensional LF model was deliberate: domain experts judged that coarsening the mesh of their existing 3D model was
undesirable, both for its accuracy and for the time and effort needed to adapt the mesh of the furnace, and suggested
a simplified 2D axisymmetric model instead.
Its error does not fade under refinement, and, as we show, it is not local in space: the axisymmetric central crucible has a large error even
though both models resolve it identically. Whether such a gap calls for a nonlinear correction, or whether its structure can
be captured more simply, is an open question with direct practical consequences.
The present study grew out of the question of whether MF-POD \citep{conti2024} carries
over to such an LF model.

Multi-fidelity data enter reduced-order modelling in other ways as well.
The MFPOD of \citet{aretz2026} uses low-fidelity snapshots to construct the POD basis itself. It is not to be
confused with the MF-POD of \citet{conti2024}, where the basis is computed from the HF data and the LF model supplies the inputs
of the regression.
\citet{riva2026} train shallow recurrent decoders (SHRED) \citep{williams2023} on trajectories of a low-fidelity model to
reconstruct the high-fidelity fields of a molten salt fast reactor.
A reactor core, like a graphitisation furnace, is a hostile environment for sensors, and in earlier work the same group used SHRED
to reconstruct the reactor state from measurements outside the core \citep{riva2025}.
On the same furnace simulation data as used here, \citet{pandey2026} in his master's thesis built SHRED surrogates from the heating
power, the energy signals and the pyrometer reading, and used them for model predictive control of the furnace.

In this work, we study the recovery of the 3D temperature field of an inductively heated graphitisation furnace from its
simplified 2D axisymmetric simulation. We compare MF-POD \citep{conti2024} and progressive multi-fidelity learning \citep{conti2026} with a lagged linear least-squares map from the 2D field to the 3D POD coefficients, which we call the linear
lift. To ensure the LF and HF data can be expressed in the same basis in MF-POD, we ``rotate'' the 2D data into 3D using
nearest-neighbour interpolation; on the other hand, the progressive model allows for input of varying dimension.
All methods use the same cross-validation folds, POD basis and error metric, the mean absolute error (MAE) of the
3D temperature over the nodes, time steps and test runs (Section~\ref{sec:eval}). Our contributions are:
\begin{itemize}
    \item A controlled comparison of two methods from the literature \citep{conti2024, conti2026} on a problem of industrial type whose
    fidelity levels differ in dimension. We show that, with the 2D field available, the two methods are statistically indistinguishable.
    \item A linear alternative that outperforms both of the methods from the literature. A lagged least-squares map from the 2D field to the 3D POD
    coefficients reaches an MAE of \res{lift-mae-48}\degC at 48 modes, less than one third the MAE of MF-POD and outperforming it on all 35 test runs. With 10 training runs it is already more accurate than MF-POD with 22, and it generalises
    to unseen irregular schedules.
    \item An explanation of why the correction is nearly linear: the 2D model errs mainly through a misplaced conduction
    time scale, which a lagged linear map can represent.
    \item Practical guidance and limits: the remaining error lies in the hour after a power change, and neural surrogates
    remain necessary when no 2D simulation is available, yielding an MAE of \res{cv16-EP-mfpod-mae}\degC from the net energy and the
    pyrometer reading alone.
\end{itemize}

The study uses a single simulated furnace with 35 heating schedules. Transfer to an operating industrial furnace,
which may be more strongly nonlinear, remains future work.

The remainder of the paper is organised as follows.
Section~\ref{sec:problem} describes the two furnace models, the heating schedules and the discrepancy between them.
Section~\ref{sec:methods} introduces the POD representation, the two neural surrogates, the linear lift and the evaluation protocol.
Section~\ref{sec:results} compares the neural surrogates, analyses the linear lift, its data requirements and its extrapolation,
locates its remaining error and reports the computational cost.
Section~\ref{sec:discussion} discusses why the correction is nearly linear and why the networks fall short, and
Section~\ref{sec:conclusion} concludes.
The finite element models used to generate the data are specified in Appendix~\ref{app:comsol}.

\section{Problem and data}\label{sec:problem}

This section details the finite element models and data used in this study.

\subsection{The proof-of-concept furnace models}

We consider two furnace models implemented in COMSOL Multiphysics \citep{comsol} for the purpose of dissemination and proof-of-concept.
The first is a 3D model designed to represent the setup in real operations, consisting of a central crucible surrounded by
five symmetrically placed satellite crucibles; see Figure \ref{fig:geom3d}.
As mentioned in the introduction, the simplified axisymmetric 2D model preserves the thermal mass by turning the 3D model's
five satellite crucibles into an annulus of the same volume and height, see Figure \ref{fig:geom2d}.
The geometry and material properties are  described in Appendix~\ref{app:comsol}, where the regions and materials of both models are
sketched in Figure~\ref{fig:regions}. The same model is
also presented in \citet{pandey2026}.

\subsubsection{Governing equations}
Both models solve transient nonlinear heat conduction for the temperature \(T(\bs{x}, t)\) in a fixed domain \(\Omega\) with
boundary \(\partial\Omega\), modelled by the following initial value problem over the time interval \([0, t_f]\) for some final time \(t_f\):
\begin{equation}\label{eq:heat}
  \begin{aligned}
    \rho\, c_p \frac{\partial T}{\partial t} - \nabla \cdot \big( k(T) \nabla T \big)
      &= Q_{\mathrm{ind}} + Q_{\mathrm{cool}} && \text{in } \Omega \times (0, t_f], \\
    k(T) \nabla T \cdot \bs{n} &= 0 && \text{on } \partial\Omega \times (0, t_f], \\
    T(\cdot, 0) &= 20\degC && \text{in } \Omega,
  \end{aligned}
\end{equation}
where \(\bs{n}\) is the outward unit normal on \(\partial\Omega\).
The density \(\rho\), specific heat capacity \(c_p\) and thermal conductivity \(k\) depend on the material region and, for most materials,
on temperature.
The zero-flux condition holds on the outer surface of the furnace, which loses heat through the
volumetric sink in the water-cooled jacket (below) rather than through a boundary condition, as well as on the symmetry axis of the
2D model and on the two symmetry planes of the 3D wedge. The induction heating is not resolved electromagnetically, but enters as a prescribed
volumetric source \(Q_{\mathrm{ind}} = q_0\, p(t)\), with \(q_0 = 2\,\mathrm{MW/m^3}\), in the radial susceptor wall only,
where \(p(t) \in [0, 1]\) is the power fraction of the heating schedule (Section~\ref{sec:schedules}). At full power this gives
1.87\,MW in total. The water cooling is a volumetric sink \(Q_{\mathrm{cool}} = h_c (T_\text{cw} - T)\) in the water-cooled jacket surrounding the furnace insulation,
with \(h_c = 10\,\mathrm{kW/(m^3\,K)}\) and cooling water temperature \(T_\text{cw} = 20\degC\).

\subsubsection{Discretisation and data}
Both models are integrated with COMSOL's adaptive time stepping over a 30\,h horizon. The temperature fields are exported at \res{nodes-2d}
(2D) and \res{nodes-3d} (3D) nodes every 0.5\,h, giving 61 snapshots per run, together with the input and cooling energies and a pyrometer
reading. A 30\,h run of the 3D model takes about 10--12 minutes, and the 2D model is about five times faster; these figures are approximate.

The pyrometer sits at the top of the hot zone, the underside of the susceptor lid, at \(r = 0.27\)\,m and \(z = 1.20\)\,m
(in the 3D model on the \(36^\circ\) symmetry plane), and its reading is taken from the 3D model.
Pyrometers may become unreliable at high temperature, so we use a simulated sensor error: below 1500\degC the reading is exact,
and above it the reading switches at random between a nearly correct value and a strongly biased one, always between 5 and
100\degC below the true temperature.  Because the true temperature changes by about
\res{pyro-step-change}\degC per half hour there, the reading often sits at one of these limits: typically about 100\degC low while the furnace
heats, and typically 5\degC low while it cools. Of the readings above 1500\degC, \res{pyro-share-low}\,\% are 90--100\degC low and
\res{pyro-share-near}\,\% are within 15\degC of the truth; the median deviation is \res{pyro-median-dev}\degC.

\begin{figure}
  \centering
  \begin{subfigure}[b]{0.4\textwidth}
    \centering\includegraphics[width=\linewidth]{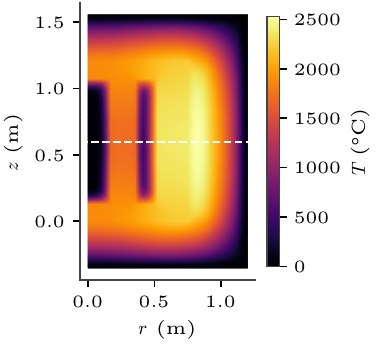}
    \caption{2D axisymmetric model}\label{fig:geom2d}
  \end{subfigure}\hfill
  \begin{subfigure}[b]{0.55\textwidth}
    \centering\includegraphics[width=\linewidth]{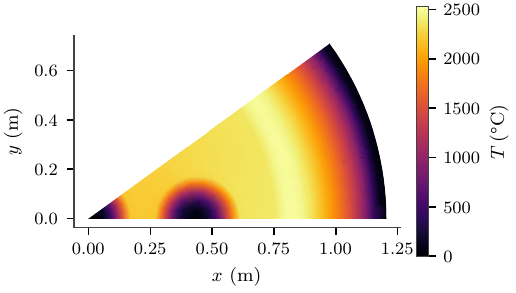}
    \caption{3D model, horizontal slice at \(z = 0.6\)\,m}\label{fig:geom3d}
  \end{subfigure}
  \caption{Temperature after 7\,h of heating (run 17); the dashed line in (a) marks the height of the slice in (b).}
  \label{fig:geometry}
\end{figure}

\subsection{Heating schedules}\label{sec:schedules}

\begin{figure}
    \centering
    \includegraphics[width=0.6\textwidth]{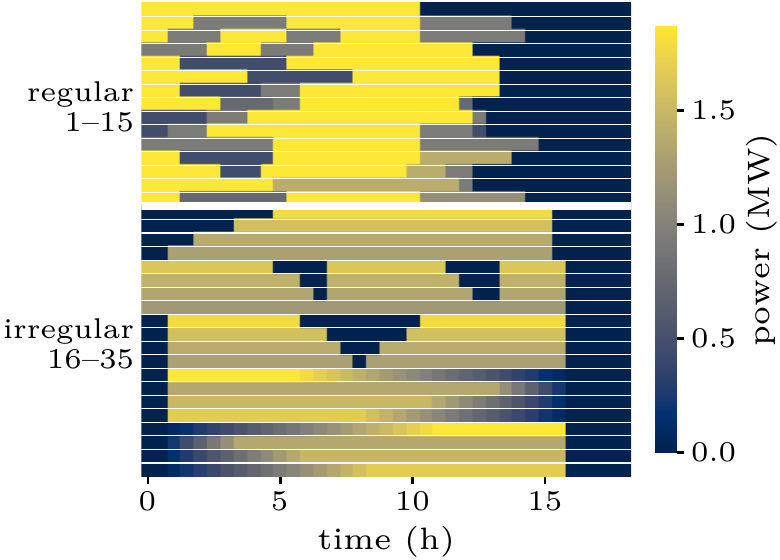}
    \caption{The 35 power schedules, regular (1--15) and irregular (16--35).
    The power does not exceed the full power of 1.87\,MW, and every schedule delivers a nominal input energy of 18.66\,MWh.
    Only the first 18\,hours are shown, since there is no power input after hour 16.}
    \label{fig:plans}
\end{figure}

The data comes from 35 power schedules, each simulated with both the 2D and the 3D model over a 30\,h horizon.
Each schedule prescribes the power fraction \(p(t) \in [0, 1]\) as a piecewise-constant function on a 0.5\,h grid, so that the input
power \(q_0 V_{\mathrm{sus}}\, p(t)\), with \(V_{\mathrm{sus}}\) the volume of the radial susceptor wall, does not exceed the full
power of 1.87\,MW. All schedules deliver the same nominal input energy, equivalent to 10\,h at full power, i.e.\ 18.66\,MWh,%
\footnote{The input energies integrated by COMSOL lie between \res{emin-mwh} and \res{emax-mwh}\,MWh.}
and switch the power off by 16\,h, so that the remainder of the horizon is free cooling.
The 15 regular schedules (1--15), designed with realistic operations in mind, alternate between full power and lower levels of 0.25 to 0.75 of full power.
Of the 20 irregular schedules (16--35) designed to explore more varied operational scenarios, twelve switch between off and a single level of 0.65 to 0.95 of full power, four (28--31) hold a level of 0.73 to 1 of full power and then ramp the power down to zero in equal steps,
and four (32--35) ramp the power up to such a level in equal steps and then hold it; see Figure~\ref{fig:plans}.

\subsection{The simplified 2D to 3D discrepancy}\label{sec:discrepancy}
\begin{figure}
    \centering
    \includegraphics[width=0.8\textwidth]{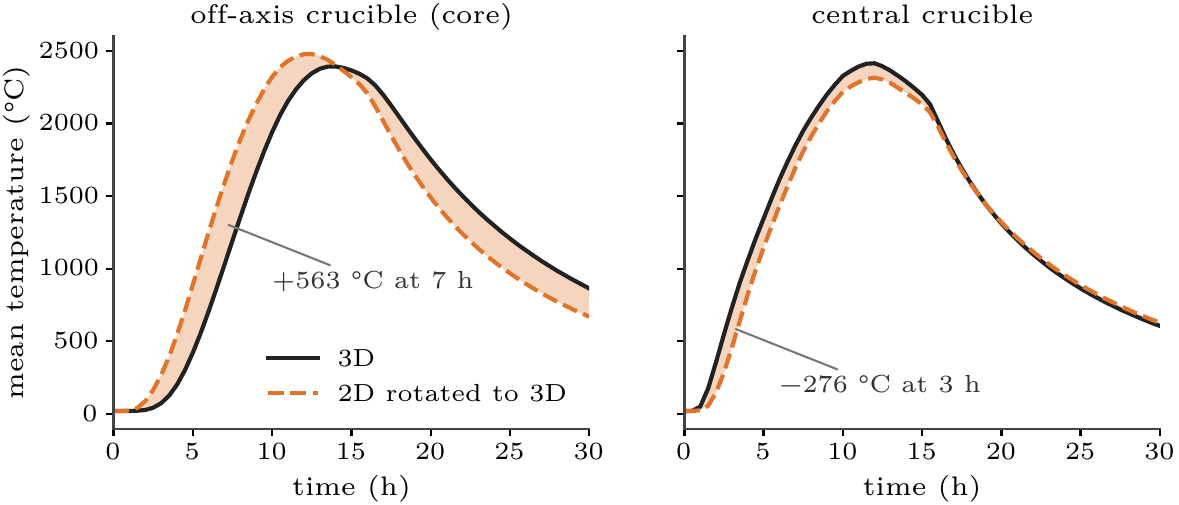}
    \caption{Region-mean temperature for 2D rotated to 3D and 3D, averaged over all 35 runs.
    The shaded region highlights the temperature transient discrepancy.}
    \label{fig:bias}
\end{figure}

The axisymmetric 2D furnace model is designed to have the same volumetric heat content as in the more realistic 3D model.
However, since the annulus replacing the 3D satellite crucibles retains their height and total volume, this leaves only its
radial width as a free parameter. Therefore, it comes at the cost of not being able to capture both the heat content and conduction
length of the 3D model accurately. Furthermore, in 3D the gaps between the satellite crucibles let heat reach the
central crucible through the gas, which at high temperature conducts mainly by radiation (Appendix~\ref{app:comsol}); the annulus of the
2D model largely blocks this path. As a consequence, there is a systematic bias between the 2D and 3D temperature fields, illustrated in
Figure \ref{fig:bias}, which highlights the region-mean temperature discrepancy between the 2D and 3D models averaged over all 35 runs.

\section{Methodology}\label{sec:methods}
As mentioned in the previous section, the meshes of the finite element models consist of several thousand nodes.
For our data-driven analysis, we retain only the point cloud of nodes with their temperature values over time. Moreover, we retain only the nodes in the crucibles and in the innermost 50\,mm of the susceptor (side wall, floor and lid),
and filter out all others, including the gas-filled gap between them.
In order to further reduce the computational complexity for our chosen surrogate models, we make use of proper orthogonal decomposition
(POD) to compress the data. Let \(\bs{u}_3(t) \in \R^{N_3}\) denote the temperatures at the \(N_3\) nodes of the 3D mesh at time \(t\),
and \(\bs{u}_2(t) \in \R^{N_2}\) those at the \(N_2\) nodes of the 2D mesh, counting only the nodes in the retained regions:
\(N_3 = \res{nodes-3d-eval}\) and \(N_2 = \res{nodes-2d-eval}\). Sampling a production run at \(n_t\) time instances, where we can
expect \(N_3 \gg n_t\), we assemble the snapshot matrix \(U_3 = [\bs{u}_3(t_1), \dots, \bs{u}_3(t_{n_t})] \in \R^{N_3 \times n_t}\),
and similarly \(U_2 \in \R^{N_2 \times n_t}\).
For the specific case of our data, \(n_t = 61\) with \(t_k = (k-1) \Delta t\) for \(k = 1, \dots, 61\), where \(\Delta t\) is the
time step between snapshots.

\subsection{POD basis and 2D-to-3D extrapolation}
We compute the 3D POD basis \(\Phi_3 \in \R^{N_3 \times n_3}\), with \(n_3 = 16\), 32 or 48 modes, from the snapshots of all training runs.
In cross-validation, the basis is computed from the training runs of each fold only.
The corresponding prediction of the true 3D temperature field \(\bs{u}_3\) is then \(\hat{\bs{u}}_3 = \Phi_3 \hat{\bs{a}}\),
where \(\hat{\bs{a}}\) is the predicted POD coefficients from whichever method we use.
Since the columns of \(\Phi_3\) are orthonormal, the projection \(\hat{\bs{u}}_3 = \Phi_3 \Phi_3^\tp \bs{u}_3\),
i.e.\ \(\hat{\bs{a}} = \bs{a} \coloneqq \Phi_3^\tp \bs{u}_3\), is the field in the span of the basis closest to
\(\bs{u}_3\) in the Euclidean norm over the nodes, at every time step. We call its error the \emph{POD floor}:
no method that predicts POD coefficients can have a lower root-mean-square error (RMSE). We report the floor as an MAE
like all other errors; for the absolute error it is not a strict lower bound, but in practice it is not reached.

When extrapolating from the axisymmetric 2D field to the 3D nodes, each 3D node located at \((x, y, z)\) takes the 2D value at
the nearest point \((r, z)\), where \(r = \sqrt{x^2+y^2}\).
That is, the 2D field is rotated about the \(z\)-axis into 3D, with no angular variation.
We denote this operation by \(\Rot \in \{0,1\}^{N_3 \times N_2}\), a matrix with a single one in each row,
and project the rotated field onto the 3D basis:
\begin{equation}\label{eq:2Drot3D}
    \tilde{\bs{a}} = \Phi_3^\tp \Rot \bs{u}_2 .
\end{equation}
The 2D field can also be expressed in its own POD basis \(\Phi_2 \in \R^{N_2 \times n_2}\), with \(n_2 = 64\) modes,
computed from the 2D training snapshots, giving
\begin{equation}\label{eq:2Dcoef}
    \bs{b} = \Phi_2^\tp \bs{u}_2 .
\end{equation}
We refer to the 2D and 3D models as low and high fidelity (LF and HF) in the text,
but index all quantities by dimension in formulas. Coefficient vectors are named after the basis they are expressed in:
\(\bs{a}\) and \(\tilde{\bs{a}}\) are both coordinates with respect to \(\Phi_3\) and can be compared and subtracted directly,
the tilde marking that \(\tilde{\bs{a}}\) originates from the 2D model, while \(\bs{b}\) belongs to the 2D basis.
Our \(\bs{a}\) and \(\tilde{\bs{a}}\) respectively correspond to the HF and LF coefficients in \citet{conti2024}.

\subsection{Multi-fidelity network models}
Both network models tested here make use of POD compression to reduce problem dimensionality and computational cost to a level
manageable for laptop-scale training.
Moreover, both models use recurrent neural networks, in the form of long short-term memory (LSTM) networks \citep{hochreiter1997},
to learn the temporal evolution of the system by processing sequences of input data over time.

\subsubsection{MF-POD}
Following \citet{conti2024}, the MF-POD network is trained in the following way. The rotated LF coefficients \(\tilde{\bs{a}}\) at each
time step \(t\) are concatenated with other process parameters \(\mu\) and time itself \(t\), and together with the HF coefficients
\(\bs{a}\) they make up input-output pairs for training. To augment the training data further, we use sliding windows of 10 time steps (5\,h), unless stated otherwise,
to create several sequences of input-output pairs. The network consists of an LSTM encoder and a shallow feedforward decoder
trained to give predictions \(\hat{\bs{a}}\) of the HF coefficients \(\bs{a}\) directly:
\begin{equation*}
    \mathrm{NN}\colon \begin{bmatrix}
        \tilde{\bs{a}}(t) & \mu(t) & t
    \end{bmatrix} \mapsto \hat{\bs{a}}(t).
\end{equation*}
Here \(\mu(t)\) may consist of the instantaneous values of process parameters such as power and pyrometer readings.
However, since the underlying process \eqref{eq:heat} does not depend explicitly on time, only implicitly through the state,
we omit the time input \(t\) from the network. Another motivation for this approach is that the network should learn the intrinsic
dynamics of the system rather than relying on memorisation of common temporal patterns in the training data.
Moreover, we find that predicting the correction to the rotated LF coefficients \(\tilde{\bs{a}}\), namely \(\bs{a} - \tilde{\bs{a}}\),
gives better results, despite the rather simple extrapolation from 2D to 3D to obtain \(\tilde{\bs{a}}\). That is, we learn a map
\begin{equation*}
    \mathrm{NN}\colon \begin{bmatrix}
        \tilde{\bs{a}}(t) & \mu(t)
    \end{bmatrix} \mapsto \widehat{\bs{a} - \tilde{\bs{a}}}(t),
\end{equation*}
which we add back to \(\tilde{\bs{a}}(t)\) to obtain the final prediction of the HF coefficients,
\begin{equation*}
    \hat{\bs{a}}(t) = \tilde{\bs{a}}(t) + \widehat{\bs{a} - \tilde{\bs{a}}}(t).
\end{equation*}

\subsubsection{Progressive multi-fidelity network}\label{sec:prog}
Building upon the ideas of MF-POD, the recent paper by \citet{conti2026} introduces a \emph{progressive multi-fidelity network}
with a hierarchy of networks, each trained to predict the high-fidelity output given the inputs available at that level.
The network is trained sequentially, training each level and then freezing its weights before moving on to the next level, and
each level produces an additive correction to the prediction of the high-fidelity output.
A natural ordering of the levels follows the availability of the inputs to the operator during process runs, so that if a higher-level
input is unavailable, one may fall back to a lower-level network that requires only the available inputs. A natural suggestion for
the problem at hand would be to start with the steering input, i.e., power and/or its derived quantities such as the cumulative
energy input or net energy, followed by the pyrometer readings, and finally the 2D field if available.

While MF-POD, as presented in \citet{conti2024}, is designed so that LF data must be mapped to the same representation as the HF data
before computing the POD coefficients, for instance through interpolation onto the HF grid, the progressive network is designed to
handle inputs in their original form, whether it is scalar quantities or POD-compressed representations of fields.

We re-implemented both networks in one PyTorch code base that shares the data pipeline, the POD basis, the loss, the optimiser
and the stopping rule, so that only the architectures differ.
As in \citet{conti2026}, all weights of earlier levels stay fixed when a new level is trained.%
\footnote{In the published implementation \citep{conti2026code}, the decoders of earlier levels remain trainable;
we have reported the issue.}

\subsection{Least-squares lift}\label{sec:lift}

A correction with memory need not be nonlinear.
As a baseline from linear system identification, motivated by the dominance of the 2D input in the network comparison
(Section~\ref{sec:res-neural}), we regress the 3D coefficients linearly on the current and past 2D coefficients.
The regressors at time \(t\) are the rotated 2D field on the 3D basis, \(\tilde{\bs{a}}(t)\) from~\eqref{eq:2Drot3D}, and the 2D field
on its own POD basis, \(\bs{b}(t)\) from~\eqref{eq:2Dcoef}, with 64 modes computed from the 2D training snapshots.
Both are linear in the 2D field,
\begin{equation*}
    \bs{z}(t) = \begin{bmatrix} \tilde{\bs{a}}(t) \\ \bs{b}(t) \end{bmatrix} = \Psi^\tp \bs{u}_2(t),
    \qquad \Psi = \big[\, \Rot^\tp \Phi_3 \ \ \Phi_2 \,\big],
\end{equation*}
and we stack them at the lags \(k \Delta t\), \(k \in \mathcal{K} = \{0, 1, 2, 4, 8, 16, 32\}\):
\begin{equation}\label{eq:lift}
    \begin{aligned}
    \hat{\bs{a}}(t) &= W^\tp \bs{x}(t), \\
    \bs{x}(t) &= \big[\, \bs{z}(t)^\tp,\ \bs{z}(t - \Delta t)^\tp,\ \bs{z}(t - 2\Delta t)^\tp,\ \bs{z}(t - 4\Delta t)^\tp,\ \dots,\
    \bs{z}(t - 32\Delta t)^\tp,\ 1 \,\big]^\tp,
    \end{aligned}
\end{equation}
where the constant entry gives the map an intercept,
with \(\Delta t = 0.5\)\,h, so that the history reaches 16\,h; at the start of a run, missing past steps repeat the first step.
With 48 modes on the 3D basis this gives \(7 \times (48 + 64) + 1 = 785\) regressors per output.
The weights solve the ridge problem
\begin{equation*}
    W = \operatorname*{arg\,min}_{W} \sum_{\text{training runs}} \sum_{t} \big\| W^\tp \bs{x}(t) - \bs{a}(t) \big\|^2
        + \lambda \|W\|_F^2
\end{equation*}
over all time steps of the training runs, where \(\|\cdot\|\) is the Euclidean norm of the coefficient residual and
\(\|W\|_F\) the Frobenius norm, the square root of the sum of the squared weights.
Each regressor is scaled to a maximum absolute value of one before the fit, so that the penalty acts on the scaled weights,
and it applies to all weights, including the intercept.
The penalty \(\lambda\) is chosen on the validation runs and settles at \(10^{-10}\), leaving the fit effectively unpenalised.
The test MAE changes little around it, with values of \res{ridge-mae-48-em12}, \res{ridge-mae-48-em10} and \res{ridge-mae-48-em8}\degC at
\(\lambda = 10^{-12}\), \(10^{-10}\) and \(10^{-8}\) with 48 modes.
The prediction is reconstructed as \(\hat{\bs{u}}_3 = \Phi_3 \hat{\bs{a}}\), as for the networks, and we call the map~\eqref{eq:lift}
the \emph{linear lift}.
A fit needs no random initialisation, and the weights can be inspected directly.

The lag set \(\mathcal{K}\) is chosen on the validation runs among 14 candidates.
Lags spaced by doubling are better than using every step: with 4\,h of history, all nine lags (0 to 8 steps) give an MAE of \res{lags-dense4h-48}\degC against
\res{lags-spaced4h-48}\degC for the spaced set, because the dense set has too many regressors for 1\,342 training snapshots.
Extending the history from 16 to 24\,h adds nothing (MAE \res{lags-spaced24h-48}\degC in both cases).
With fewer training runs the lift must shrink: there we choose the number of 2D modes (8 to 64) and the history (4 or 16\,h) on the
validation runs as well.
The same choice can be made without validation runs, by leave-one-run-out cross-validation inside the training runs, which gives MAEs
\res{nested-mae-48-n5}, \res{nested-mae-48-n10} and \res{nested-mae-48-n22}\degC with 5, 10 and 22 training runs at 48 modes.

We also train the MF-POD network on the residual of the lift, \(\bs{a} - W^\tp \bs{x}\), in place of \(\bs{a} - \tilde{\bs{a}}\), to test
whether a network can improve upon it.

\subsection{Evaluation protocol}\label{sec:eval}
All methods are evaluated by 5-fold cross-validation over the 35 runs, stratified into regular and irregular schedules, with the
same folds for every method: 22 training, 6 validation and 7 test runs per fold, so that every run is a test run exactly once.
POD bases, scalings and lifts are computed from the training runs of each fold only.
The error measure is MAE over the nodes of the evaluated region (\res{nodes-3d-eval} of the
\res{nodes-3d} 3D nodes; the crucibles and the innermost 50\,mm of the susceptor), the 61 time steps and the test runs,
with the networks evaluated as the mean of an ensemble.
To compare two methods, we pair their errors run by run and report the mean difference with a 95\,\% bootstrap confidence interval
(CI; percentile interval from 10\,000 resamples of the runs;~\citealp{efron1993}), the number of runs on which each is better, and a
two-sided Wilcoxon signed-rank test (\(p_{\mathrm{W}}\)), the recommended test for comparing two methods over many paired cases \citep{demsar2006}.
Since the runs of a fold share one trained model and the training sets of the folds overlap, the runs are not independent; we
therefore also report the corrected resampled \(t\)-test over the five fold means \citep{nadeau2003} (\(p_{\mathrm{fold}}\)), which has
little power with five folds but accounts for this dependence.
A small \(p_{\mathrm{W}}\) thus says that one method is better consistently across the test runs, and a small
\(p_{\mathrm{fold}}\) that the difference also holds across retrained models; when only \(p_{\mathrm{W}}\) is small, the difference is
consistent but not established beyond the training sets used. Neither measures the size of a difference, which is given by the
MAEs and the confidence interval.

\section{Results}\label{sec:results}

\subsection{Neural multi-fidelity surrogates}\label{sec:res-neural}
\begin{figure}
    \centering
    \includegraphics[width=0.8\textwidth]{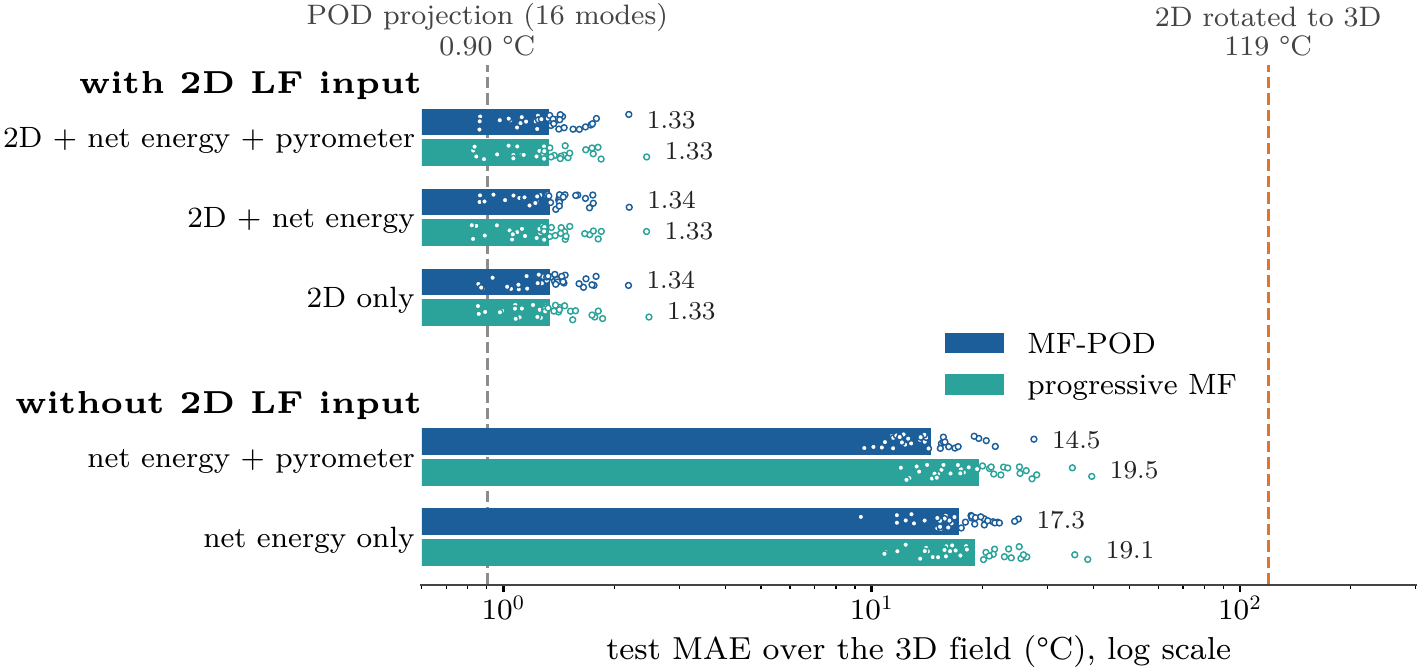}
    \caption{Test absolute errors in 5-fold cross-validation with 22 training runs, 6 validation runs, and 7 test runs.
    Dots and bars represent single runs and means, respectively, while the dashed lines show the mean absolute error of
    the 2D-to-3D rotation and the POD floor.}
    \label{fig:cv}
\end{figure}

Figure~\ref{fig:cv} and Table~\ref{tab:neural} compare MF-POD and the progressive network in 5-fold cross-validation with 16 POD modes,
pooled over the 35 test runs, for each set of inputs that may be available at prediction time, that is, the rotated 2D field (2D), the net
input energy (E) and the pyrometer reading (P). The progressive network is evaluated at the level that has seen exactly these inputs.
When the 2D field is available, we order the levels 2D \(\to\) E \(\to\) P rather than by the availability order suggested
in Section~\ref{sec:prog}. This is because under full freezing a level cannot be revised by later ones, so the most informative input has to come first,
as the comparison of the two orders below shows. Without the 2D field, the levels are E \(\to\) P. Differences are given as MF-POD minus the progressive network,
with the tests of Section~\ref{sec:eval}. Both networks are trained with an L2 penalty of \(10^{-6}\) in this comparison.

\subsubsection*{Network architecture comparison}
With the 2D field, the two architectures are indistinguishable: both with an MAE of \res{cv16-2DEP-mfpod-mae}\degC 
with all inputs, a difference of \res{cv16-2DEP-dmae}\degC (95\,\% CI \res{cv16-2DEP-cilo} to \res{cv16-2DEP-cihi}\degC), and neither the net energy nor the
pyrometer adds anything measurable. For reference, the POD projection with 16 modes gives an MAE of \res{floor-mae-16}\degC, while the 2D field
rotated to 3D yields \res{rot-mae}\degC. Without the L2 penalty, MF-POD reaches an MAE of \res{cv16-mfpod-noltwo-mae}\degC. Without the 2D field the
errors are an order of magnitude larger, and MF-POD is better than the progressive network with net energy and pyrometer on
\res{cv16-EP-won} runs, but not significantly at the fold level (Table~\ref{tab:neural}).

This choice of input order matters for the progressive network, as with the suggested order in Section~\ref{sec:prog}, E \(\to\) P \(\to\) 2D,
the progressive network reaches only an MAE of \res{order-avail-mae}\degC even at its final level, against \res{order-first-mae}\degC with the
2D field first (better on \res{order-won} runs, \(p_{\mathrm{fold}} = \res{order-pfold}\)).
A frozen level cannot be revised, so the error is minimised when the most informative input comes first.

\subsubsection*{Choice of energy signal}
Table~\ref{tab:signals} varies the energy signal given to MF-POD, that is, the net energy, the cumulative input energy (the integral of the
heating power), or the power itself. Net energy is the input energy minus the energy removed by the water cooling; in operation it
follows from the cooling-water flow and temperatures, and the cooling energies of the 2D and 3D models agree to within
\res{cool-2d3d-pct}\,\%. Input energy and power follow from the heating schedule alone. With the 2D field the choice does not matter
(\(p_{\mathrm{fold}} = \res{sig-2D-inp-pfold}\) and \res{sig-2D-pow-pfold} for input energy and power against net energy).
Without it, input energy alone is far worse than net energy (MAE \res{sig-none-inp-mae} against \res{sig-none-net-mae}\degC), and worse on every run. The apparent reason is that
the cooling energy reflects the slow heat-loss history that the network needs. Together with the pyrometer, input energy
is in fact better than net energy (on \res{sig-P-inp-won} runs and \res{sig-P-inp-folds} folds, \(p_{\mathrm{fold}} = \res{sig-P-inp-pfold}\)).
A possible explanation is that the pyrometer already measures the thermal state of the hot zone, so that the heating history in the
input energy adds more than the combined signal of heating and losses in the net energy; we have not tested this, and the difference
stems from a single training setting.
Power alone gives far worse results without the 2D field (MAE of \res{sig-none-pow-mae}\degC, worse than net energy on every run): as it is an instantaneous signal,
it gives the network only the 5\,h of heating history within its input window, whereas the cumulative energies contain information from the whole history.

\begin{table}
    \centering
    \caption{Test errors (\celsius) of MF-POD and the progressive network (prog.) with 16 POD modes, 5-fold cross-validation over the
    35 runs, for each set of inputs: the 2D field, the net input energy (E) and the pyrometer reading (P). \(\Delta\)MAE: MF-POD minus
    progressive, with 95\,\% confidence interval; won: runs on which MF-POD has the lower MAE; \(p_{\mathrm{W}}\), \(p_{\mathrm{fold}}\):
    paired tests (Section~\ref{sec:eval}).}
    \label{tab:neural}
    \small
    \setlength{\tabcolsep}{4pt}
    \begin{tabular}{@{}lcccccccc@{}}
        \toprule
        & \multicolumn{2}{c}{MAE} & \multicolumn{2}{c}{RMSE} & & & & \\
        \cmidrule(lr){2-3}\cmidrule(lr){4-5}
        Inputs & MF-POD & prog. & MF-POD & prog. & \(\Delta\)MAE [95\,\% CI] & won & \(p_{\mathrm{W}}\) & \(p_{\mathrm{fold}}\) \\
        \midrule
        2D + E + P & \res{cv16-2DEP-mfpod-mae} & \res{cv16-2DEP-prog-mae} & \res{cv16-2DEP-mfpod-rmse} & \res{cv16-2DEP-prog-rmse} & \res{cv16-2DEP-dmae} [\res{cv16-2DEP-cilo}, \res{cv16-2DEP-cihi}] & \res{cv16-2DEP-won} & \res{cv16-2DEP-pw} & \res{cv16-2DEP-pfold} \\
        2D + E & \res{cv16-2DE-mfpod-mae} & \res{cv16-2DE-prog-mae} & \res{cv16-2DE-mfpod-rmse} & \res{cv16-2DE-prog-rmse} & \res{cv16-2DE-dmae} [\res{cv16-2DE-cilo}, \res{cv16-2DE-cihi}] & \res{cv16-2DE-won} & \res{cv16-2DE-pw} & \res{cv16-2DE-pfold} \\
        2D & \res{cv16-2D-mfpod-mae} & \res{cv16-2D-prog-mae} & \res{cv16-2D-mfpod-rmse} & \res{cv16-2D-prog-rmse} & \res{cv16-2D-dmae} [\res{cv16-2D-cilo}, \res{cv16-2D-cihi}] & \res{cv16-2D-won} & \res{cv16-2D-pw} & \res{cv16-2D-pfold} \\
        \midrule
        E + P & \res{cv16-EP-mfpod-mae} & \res{cv16-EP-prog-mae} & \res{cv16-EP-mfpod-rmse} & \res{cv16-EP-prog-rmse} & \res{cv16-EP-dmae} [\res{cv16-EP-cilo}, \res{cv16-EP-cihi}] & \res{cv16-EP-won} & \res{cv16-EP-pw} & \res{cv16-EP-pfold} \\
        E & \res{cv16-E-mfpod-mae} & \res{cv16-E-prog-mae} & \res{cv16-E-mfpod-rmse} & \res{cv16-E-prog-rmse} & \res{cv16-E-dmae} [\res{cv16-E-cilo}, \res{cv16-E-cihi}] & \res{cv16-E-won} & \res{cv16-E-pw} & \res{cv16-E-pfold} \\
        \bottomrule
    \end{tabular}
\end{table}

\begin{table}
    \centering
    \caption{Test MAE (\celsius) of MF-POD with different energy signals, otherwise as in Table~\ref{tab:neural}. P: pyrometer.}
    \label{tab:signals}
    \small
    \begin{tabular}{@{}lccc@{}}
        \toprule
        Energy signal & 2D + signal & signal only & signal + P \\
        \midrule
        Net energy (input \(-\) 3D cooling) & \res{sig-2D-net-mae} & \res{sig-none-net-mae} & \res{sig-P-net-mae} \\
        Input energy & \res{sig-2D-inp-mae} & \res{sig-none-inp-mae} & \res{sig-P-inp-mae} \\
        Power & \res{sig-2D-pow-mae} & \res{sig-none-pow-mae} & \res{sig-P-pow-mae} \\
        \bottomrule
    \end{tabular}
\end{table}

\subsection{The linear lift}
The comparison above shows that the 2D field is what makes the surrogates accurate, and that the architecture does not
matter when the 2D field is available.
This raises the question of whether the correction needs a network at all, or whether a linear map with memory suffices. This is what the linear lift of Section~\ref{sec:lift} tests.

\subsubsection*{Comparison with MF-POD}
Figure~\ref{fig:lift} (left) compares the linear lift with MF-POD on the rotated 2D field as the number of 3D POD modes grows,
with both networks now trained without L2 penalty and for up to 15\,000 epochs.
The lift follows the POD floor and reaches \res{lift-mae-48}\degC at 48 modes, while MF-POD improves between 16 and
32 modes but then levels off at \res{mfpod-mae-48}\degC.
The lift is better on every run and in every fold at all three mode counts, and its advantage grows from \res{mfpod-ratio-16} to
\res{mfpod-ratio-48} times.
The RMSEs at 48 modes, \res{rmse-lift-48}\degC for the lift and \res{rmse-mfpod-48}\degC for MF-POD, show similar behaviour.
The L2 penalty affects network performance: with the penalty of \(10^{-6}\) used in Section~\ref{sec:res-neural}, MF-POD stays above
1\degC at every mode count, whereas the ridge of the lift was chosen on validation data from the start.
Across the five folds, the lift MAE at 48 modes ranges from \res{lift-fold-min-48} to \res{lift-fold-max-48}\degC.

\subsubsection*{History and inputs}
Table~\ref{tab:ablation} shows how the history affects the linear lift performance.
\emph{Current} uses the present time step only, \emph{4\,h} adds lags of 1, 2, 4 and 8 steps, and \emph{16\,h} further lags of 16 and 32 steps
of length \(\Delta t = 0.5\)\,h. We observe that at 32 modes, the MAE falls from \res{abl-a-now-32}\degC with the rotated 2D
field at the current step to \res{abl-ab-16h-32}\degC with the 2D field also on its own basis and 16\,h of history.
To test whether the networks merely lack the information provided to the lift, Table~\ref{tab:info} gives them its inputs, at 48 modes and
trained without L2 penalty (5 members, up to 15\,000 epochs). The networks that receive \(\bs{b}\), and the progressive network at every level, are trained on windows of 33 time steps instead of 10, so that they see the same 16\,h of history as the lift. The best network reaches an MAE of \res{info-mfpodb-mae}\degC, against \res{info-lift-mae}\degC for the linear lift, which is better on every run and in
every fold. About half of the networks with 33-step windows were still improving when they reached the epoch limit, so longer training
might reduce their errors somewhat. In the fold where all MF-POD networks given \(\bs{b}\) stopped before the limit, however, the
error of the lift was still about three times lower. MF-POD trained on the residual
of the lift reduces its error by only \res{info-liftnet-gain}\degC.

\subsubsection*{Fewer training runs}
\begin{figure}
    \centering
    \includegraphics[width=0.8\textwidth]{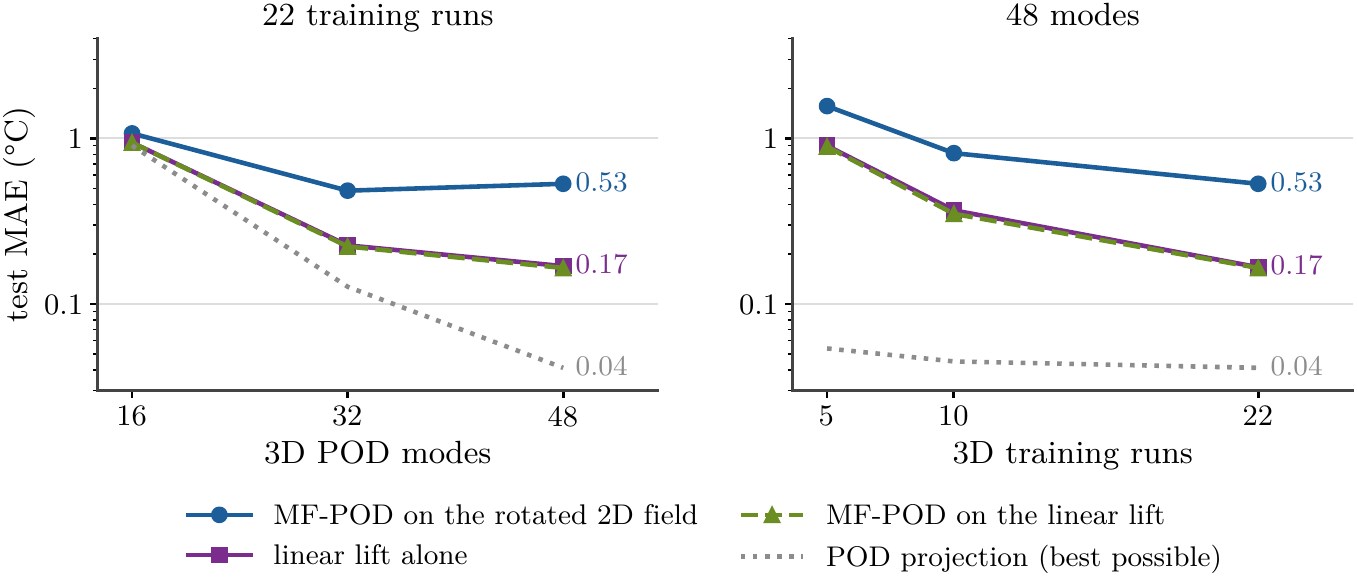}
    \caption{Test MAE of MF-POD on the rotated 2D field, the linear lift alone, MF-POD on the linear lift, and the POD
    projection. Left: against the number of 3D POD modes, with 22 training runs and the lift with 16\,h history and 64 2D modes.
    Right: against the number of 3D training runs at 48 modes, with the lift size chosen on the validation runs (Table~\ref{tab:ntrain}).}
    \label{fig:lift}
\end{figure}

Table~\ref{tab:ntrain} and Figure~\ref{fig:lift} (right) repeat the comparison with fewer 3D training runs.
For 5 and 10 runs, three random training subsets are drawn per fold and the bases and models are refitted, giving 105 test results;
22 runs is the full cross-validation. Here the linear lift has its size (2D modes and history) chosen on the validation runs.
Ten training runs bring its MAE to \res{nt10-lift-mae}\degC, already below MF-POD trained on 22 runs, and
the gap widens with more data: the error of MF-POD is \res{nt5-ratio} times that of the lift with 5 training runs and \res{nt22-ratio} times with 22.

\subsubsection*{The remaining error}\label{sec:res-errors}
The remaining error of the lift lies in the transient after a change of the heating power.
Of the worst 0.1\,\% of the pointwise errors at 48 modes, \res{err-near}\,\% occur within 1\,h after a change of the heating power
(counting the start of a run, when the heating is switched on), although such steps make up only \res{err-steps-near}\,\% of
all time steps; more than 4\,h after a change there are none (\res{err-far}\,\%).
In space, these worst errors are only mildly concentrated: \res{err-cru-share}\,\% lie in the crucibles, which hold \res{err-cru-nodes}\,\% of the evaluated nodes.
They are not caused by the basis: at these points the mean absolute error of the POD projection is \res{err-top-floor}\degC,
against \res{err-top-lift}\degC for the lift (larger there by selection).
The lift is thus least accurate right after a power step.
Possible reasons are the temperature dependence of the material properties, which makes the correction nonlinear there, and the
sampling with \(\Delta t = 0.5\)\,h, which resolves the first hour of the response with only two steps; we have not separated them.

\begin{table}
    \centering
    \caption{Test MAE (\celsius) of the linear lift by regressors and length of history, 5-fold cross-validation.
    \(\tilde{\bs{a}}\): rotated 2D field on the 3D basis~\eqref{eq:2Drot3D}; \(\bs{b}\): 2D field on its own basis~\eqref{eq:2Dcoef}.}
    \label{tab:ablation}
    \small
    \begin{tabular}{@{}lccccccccc@{}}
        \toprule
        & \multicolumn{3}{c}{16 modes} & \multicolumn{3}{c}{32 modes} & \multicolumn{3}{c}{48 modes} \\
        \cmidrule(lr){2-4}\cmidrule(lr){5-7}\cmidrule(l){8-10}
        Inputs & current & 4\,h & 16\,h & current & 4\,h & 16\,h & current & 4\,h & 16\,h \\
        \midrule
        \(\tilde{\bs{a}}\) & \res{abl-a-now-16} & \res{abl-a-4h-16} & \res{abl-a-16h-16} & \res{abl-a-now-32} & \res{abl-a-4h-32} & \res{abl-a-16h-32} & \res{abl-a-now-48} & \res{abl-a-4h-48} & \res{abl-a-16h-48} \\
        \(\tilde{\bs{a}}\), \(\bs{b}\) & \res{abl-ab-now-16} & \res{abl-ab-4h-16} & \res{abl-ab-16h-16} & \res{abl-ab-now-32} & \res{abl-ab-4h-32} & \res{abl-ab-16h-32} & \res{abl-ab-now-48} & \res{abl-ab-4h-48} & \res{abl-ab-16h-48} \\
        \midrule
        POD floor & \multicolumn{3}{c}{\res{abl-floor-16}} & \multicolumn{3}{c}{\res{abl-floor-32}} & \multicolumn{3}{c}{\res{abl-floor-48}} \\
        \bottomrule
    \end{tabular}
\end{table}

\begin{table}
    \centering
    \caption{Networks given the inputs of the linear lift: test MAE (\celsius) at 48 modes, 5-fold cross-validation. E: net input energy.
    Lift better: runs and folds on which the linear lift alone has the lower MAE, with \(p_{\mathrm{fold}}\) for that difference.}
    \label{tab:info}
    \small
    \begin{tabular}{@{}llccc@{}}
        \toprule
        Model & Inputs & MAE (\celsius) & lift better (runs, folds) & \(p_{\mathrm{fold}}\) \\
        \midrule
        MF-POD & \(\tilde{\bs{a}}\), E & \res{info-mfpod-mae} & \res{info-mfpod-won}, \res{info-mfpod-folds} & \res{info-mfpod-pfold} \\
        MF-POD & \(\tilde{\bs{a}}\), \(\bs{b}\), E & \res{info-mfpodb-mae} & \res{info-mfpodb-won}, \res{info-mfpodb-folds} & \res{info-mfpodb-pfold} \\
        Progressive, level 0 & \(\tilde{\bs{a}}\) & \res{info-progL0-mae} & \res{info-progL0-won}, \res{info-progL0-folds} & \res{info-progL0-pfold} \\
        Progressive, level 1 & \(+\,\bs{b}\) & \res{info-progL1-mae} & \res{info-progL1-won}, \res{info-progL1-folds} & \res{info-progL1-pfold} \\
        Progressive, level 2 & \(+\,\)E & \res{info-progL2-mae} & \res{info-progL2-won}, \res{info-progL2-folds} & \res{info-progL2-pfold} \\
        \midrule
        Linear lift & \(\tilde{\bs{a}}\), \(\bs{b}\), 16\,h & \res{info-lift-mae} & -- & -- \\
        Linear lift + MF-POD & lift, E & \res{info-liftnet-mae} & \res{info-liftnet-won} & -- \\
        POD floor & & \res{info-floor-mae} & -- & -- \\
        \bottomrule
    \end{tabular}
\end{table}

\begin{table}
    \centering
    \caption{Test MAE (\celsius) at 48 modes versus the number of 3D training runs. Ratio: MF-POD / linear lift; lift better:
    test results and folds on which the linear lift has the lower MAE.}
    \label{tab:ntrain}
    \small
    \begin{tabular}{@{}cccccccc@{}}
        \toprule
        Training runs & POD floor & Linear lift & Lift + MF-POD & MF-POD & Ratio & Lift better & \(p_{\mathrm{fold}}\) \\
        \midrule
        5 & \res{nt5-floor-mae} & \res{nt5-lift-mae} & \res{nt5-liftnet-mae} & \res{nt5-net-mae} & \res{nt5-ratio} & \res{nt5-won}, \res{nt5-folds} & \res{nt5-pfold} \\
        10 & \res{nt10-floor-mae} & \res{nt10-lift-mae} & \res{nt10-liftnet-mae} & \res{nt10-net-mae} & \res{nt10-ratio} & \res{nt10-won}, \res{nt10-folds} & \res{nt10-pfold} \\
        22 & \res{nt22-floor-mae} & \res{nt22-lift-mae} & \res{nt22-liftnet-mae} & \res{nt22-net-mae} & \res{nt22-ratio} & \res{nt22-won}, \res{nt22-folds} & \res{nt22-pfold} \\
        \bottomrule
    \end{tabular}
\end{table}

\subsection{Extrapolation to unseen schedules}
In Table~\ref{tab:extrap}, the models are trained on the 15 regular schedules and schedule 17, tested on 10 irregular schedules and
validated on the remaining 9. The linear lift with validation-chosen size uses \res{ex-chosen-2d} 2D modes and \res{ex-chosen-hist}
of history at every mode count, and is better than MF-POD on all \res{ex-nruns} test runs at every mode count (Wilcoxon
\(p = \res{ex-pw-max}\), the smallest possible with 10 runs). At 48 modes it gives an MAE of \res{ex-liftval-48}\degC, against
\res{ex-net-48}\degC for MF-POD. Using all 64 2D modes as input instead gives too many coefficients for 16 training runs: the lift degrades
to \res{ex-lift64-48}\degC at 48 modes, and adding MF-POD on top of it gives no improvement
(\res{ex-lift64net-48}\degC). The input size must therefore be chosen from the data, as in Section~\ref{sec:lift}.

\begin{table}
    \centering
    \caption{Extrapolation to unseen schedule types: test MAE (\celsius) on 10 irregular schedules, trained on the regular 1--15 and schedule 17.}
    \label{tab:extrap}
    \small
    \begin{tabular}{@{}lccc@{}}
        \toprule
        & 16 modes & 32 modes & 48 modes \\
        \midrule
        Linear lift, size chosen on validation & \res{ex-liftval-16} & \res{ex-liftval-32} & \res{ex-liftval-48} \\
        Linear lift, all 64 2D modes & \res{ex-lift64-16} & \res{ex-lift64-32} & \res{ex-lift64-48} \\
        Linear lift (64 2D modes) + MF-POD & \res{ex-lift64net-16} & \res{ex-lift64net-32} & \res{ex-lift64net-48} \\
        MF-POD on \(\tilde{\bs{a}}\), E & \res{ex-net-16} & \res{ex-net-32} & \res{ex-net-48} \\
        \midrule
        POD floor & \res{ex-floor-16} & \res{ex-floor-32} & \res{ex-floor-48} \\
        \bottomrule
    \end{tabular}
\end{table}

\subsection{Computational cost}\label{sec:res-cost}
Table~\ref{tab:timing} lists the cost of one 30\,h run.
All surrogate steps are timed on the same machine, an \res{tim-cpu} with \res{tim-ncpu} cores.
A prediction covers the whole online pipeline for one run: projecting the 2D field on the two bases, applying the lift or the
network ensemble, and reconstructing the 3D field on the \res{nodes-3d-eval} evaluated nodes.
The networks are timed with random weights of the trained architectures, since their run time does not depend on the weights.
For comparison, a 30\,h run of the 3D COMSOL model takes about 10--12 minutes and the 2D model is about five times
faster. The two models were solved together, so separate times were not recorded; these figures are approximate, and the
hardware is not documented. For larger, more realistic furnace models the gap is expected to grow to 10--20 times: a 3D
calculation of a real furnace takes on the order of a day, against an estimated 1--2\,h for a matching 2D model.
The linear lift thus adds milliseconds to the 2D simulation, which sets the cost of a prediction.

\begin{table}
    \centering
    \caption{Computational cost of one 30\,h run (61 output steps). Simulation times are approximate; surrogate times are measured on one machine (Section~\ref{sec:res-cost}).}
    \label{tab:timing}
    \small
    \begin{tabular}{@{}lr@{}}
        \toprule
        Step & Time \\
        \midrule
        3D simulation (COMSOL)                         & approx.\,10--12\,min \\
        2D simulation (COMSOL)                         & approx.\,2\,min \\
        Linear lift, 48 modes, 2D field \(\to\) 3D field & \res{tim-lift-ms}\,ms \\
        MF-POD, 48 modes, 5 members, 2D field \(\to\) 3D field & \res{tim-mfpod48-ms}\,ms \\
        MF-POD, 16 modes, 10 members, 2D field \(\to\) 3D field & \res{tim-mfpod16-ms}\,ms \\
        \midrule
        Fitting the linear lift (22 runs, 785 regressors) & \res{tim-fit-ms}\,ms \\
        POD bases and projections, 35 runs             & \res{tim-pod-s}\,s \\
        \bottomrule
    \end{tabular}
\end{table}

\section{Discussion}\label{sec:discussion}
\subsection{Why the correction is nearly linear}
The 2D model gets the energy balance right but the internal transient wrong: the annulus replacing the satellite crucibles keeps
their thermal mass but not their conduction length (Section~\ref{sec:discrepancy}).
The 3D field is therefore close to a time-filtered version of the 2D field, with different time constants in different regions,
and a lagged linear operator in POD space is the natural model of such a filter.
The 2D field on its own basis supplies the shapes that the 3D basis cannot represent, and the lags supply the filter.
The remaining error sits in the hour after a power step (Section~\ref{sec:res-errors}), where the temperature
dependence of the material properties may make the residual nonlinear; the coarse sampling of the fast response is another
possible cause, and we have not separated the two.

\subsection{Why the networks fall short}
The gap is not a matter of gradient descent being unable to find the map: with the L2 penalty chosen appropriately, MF-POD improves
from above 1\degC to \res{mfpod-mae-48}\degC at 48 modes.
Nor is it mainly missing information: given the inputs and the history of the lift, the networks improve only to
\res{info-mfpodb-mae}\degC (Table~\ref{tab:info}).
With 22 training runs, least squares solves the dominant, nearly linear map in closed form, while a network has to find it by gradient
descent and is sensitive to its regularisation.
The error of MF-POD sits in the dominant modes: the part of the error that lies in modes 1--16, mapped back to the nodes, has an RMS of \res{modes-lstm-1-16}\degC for MF-POD
against \res{modes-lift-1-16}\degC for the lift, these modes account for \res{modes-lstm-share-1-16}\,\% of the squared error of
MF-POD, and the rotated 2D field that both correct is off by \res{modes-rot-1-16}\degC in them.
A network on top of the lift, trained on its residual, reduces the error by only \res{info-liftnet-gain}\degC.

\subsection{When networks are still needed}\label{sec:disc-networks}
Without a 2D simulation there is no field to lift, and the networks are the only option, at \res{cv16-EP-mfpod-mae}\degC from the net
energy and the pyrometer.
An industrial furnace may also be more strongly nonlinear than the proof-of-concept model, in which case a network on top of the lift could pay
off; this remains to be tested.
Networks driven by measured signals may also be needed when the furnace departs from what the 2D model assumes,
for instance when the insulation degrades: the lift then requires a 2D simulation that includes the degradation, and can only
represent degradation that varies with height and radius, whereas a network trained on the net energy and the pyrometer reading
needs no such model but has a single pyrometer to locate it by.

\subsection{Lessons for progressive multi-fidelity learning}
With full freezing, a level cannot be revised by later ones. Consequently, an ordering by availability, which is natural for operation,
may put the weakest inputs first and lock them in. In our case the 2D field should come first (Section~\ref{sec:res-neural}).

\subsection{Limitations}
The study uses one simulated proof-of-concept furnace with 35 heating schedules of equal input energy and duration, identical charges and no
deterioration of the insulation, and seven test runs per fold.
The lags are tuned to the time constants of this furnace, the pyrometer and the energy signals are taken from the simulation, and
the worst pointwise errors after power steps still reach several degrees.

\section{Conclusion and outlook}\label{sec:conclusion}

We have compared neural multi-fidelity surrogates with a lagged linear least-squares lift for recovering the 3D temperature field
of a graphitisation furnace from a simplified 2D axisymmetric simulation.
When the 2D field is available, MF-POD and the progressive network are indistinguishable, and the linear lift is more accurate
than both: at 48 modes its MAE is \res{lift-mae-48}\degC against \res{mfpod-mae-48}\degC for MF-POD, on every test run and fold.
The gap widens with more data: the error of MF-POD is \res{nt5-ratio} times that of the lift with 5 training runs and
\res{nt22-ratio} times with 22, and with 10 runs the lift is already more accurate than MF-POD with 22.
The lift needs no random initialisation, only adds milliseconds to the 2D simulation, and carries over to unseen irregular heating
schedules (MAE of \res{ex-liftval-48} against \res{ex-net-48}\degC), provided its size is chosen to match the amount of training data.
Its remaining error lies in the first hour after a power step.

These findings hold for one simulated proof-of-concept furnace: all runs have the same input energy and
feedstock charge, the insulation does not degrade, and the pyrometer and energy signals are taken from the simulation.
Runs with different charges and input energies would test whether the surrogates generalise beyond the present schedules,
and runs with degrading insulation whether they can estimate the thermal conductivity of the insulation, and possibly where it has
degraded, from the net energy and the pyrometer reading (Section~\ref{sec:disc-networks}).
On an operating furnace, additional asymmetries such as uneven furnace degradation can make the 3D field more difficult to recover from the 2D field, and noisy measurements may make the correction more
nonlinear.
Finally, the fast surrogates could be used for process optimisation and model predictive control, as explored by \citet{pandey2026}.

\subsection*{Acknowledgements}
This research is funded by the Research Council of Norway through the Green Platform project \emph{GreenBox} (project number 346625). S.T.G.\ is grateful to Johannes Tj{\o}nn{\aa}s for early discussions and providing a prototype model.
The authors used Claude Opus 5.5 (Anthropic) to assist with setting up the model comparison framework, reimplementing parts of the code in PyTorch, and preparing the manuscript.
The authors have reviewed and take responsibility for the final result.

\subsection*{Data and code availability}
The simulation data are available from data.sintef.no \citep{furnacedata}. The code that reproduces all results and figures is available at \url{https://github.com/SINTEF-Digital-Analytics-and-AI/furnace-mf-surrogate} and archived on Zenodo \citep{furnacecode}.

\bibliographystyle{apalike}
\bibliography{refs}

\clearpage
\appendix
\section{COMSOL model specifics}\label{app:comsol}

\subsection{Geometry}

The computational domain represents a graphitisation furnace consisting of a central hot zone surrounded by a graphite susceptor,
thermal insulation and an externally cooled enclosure incorporating the induction-heating system. The hot zone contains one central
crucible together with five satellite crucibles arranged symmetrically around the furnace axis. The crucibles are filled with
carbonaceous material and are positioned within the susceptor cavity.

To protect proprietary design information, the geometrical dimensions and certain construction details have been modified while
preserving the key thermal characteristics of the industrial system, including the relative placement of components, thermal masses,
dominant heat-transfer paths and symmetry relationships. The model therefore remains representative of the physical furnace and
suitable for comparing the thermal behaviour of the different modelling approaches.

\begin{figure}
    \centering
    \includegraphics[width=\textwidth]{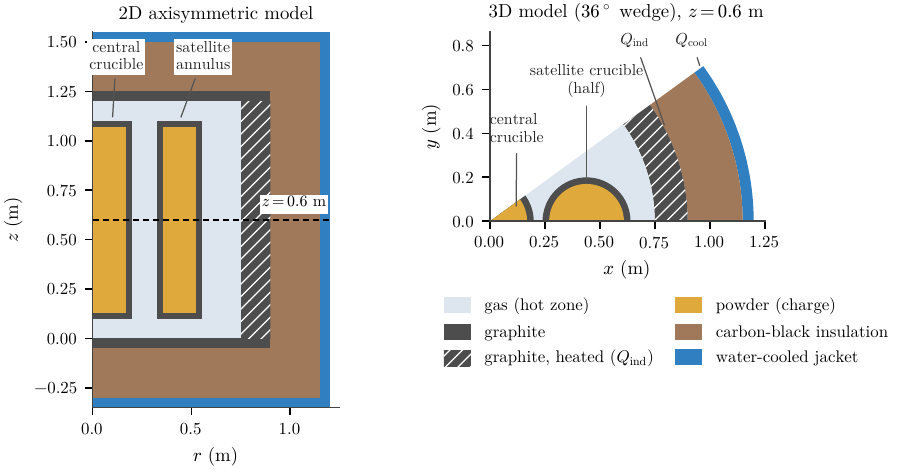}
    \caption{Regions of the furnace models, coloured by material: the 2D axisymmetric model in the \((r, z)\) plane (left) and a horizontal
    slice through the 3D wedge at the height of the dashed line (right). The induction heating \(Q_{\mathrm{ind}}\) acts in the radial
    susceptor wall (hatched) and the cooling \(Q_{\mathrm{cool}}\) in the water-cooled jacket. In 2D, the five satellite crucibles become
    an annulus of equal wall and powder volume.}
    \label{fig:regions}
\end{figure}

The 3D model exploits the rotational symmetry of the furnace and includes only a representative sector of the complete geometry
(Figure~\ref{fig:geom3d}). In the 2D axisymmetric model, the discrete satellite crucibles are replaced by an equivalent annular region.
The annulus is constructed so that the total graphite and powder volumes, and hence the overall thermal mass of the satellite assembly,
are preserved. Although not geometrically identical to the original configuration, this representation captures the principal
energy-storage characteristics while enabling a substantial reduction in computational cost. Its powder layer is, however, much
thinner in the radial direction than a satellite crucible, so heat has a shorter way to travel into it; this is the origin of the fast
heating of the 2D model discussed in Section~\ref{sec:discrepancy}.
The regions of both models are shown in Figure~\ref{fig:regions}.

\subsection{Materials}

Temperature-dependent material properties are assigned to all major furnace components, including the graphite structures, the
thermal insulation, the carbonaceous powder, the surrounding gas and the cooling system.

The gas phase is represented using an effective conductivity that combines molecular heat conduction with radiative transport through
the hot zone. This approach captures the increasing importance of radiative exchange at elevated temperatures, resulting in a
substantial enhancement of heat transfer through the gaseous region as the furnace approaches peak operating conditions.

While the specific property correlations have been adjusted to conceal proprietary data, the resulting model retains the essential
physical behaviour of the industrial furnace. In particular, the relative contributions of conduction, radiation, thermal storage and heat
transfer between the susceptor, crucibles and surrounding environment are preserved, ensuring that the conclusions drawn from the
simulations remain representative of the underlying process.

\end{document}